\documentclass[10pt,twocolumn]{article}
\usepackage[utf8]{inputenc}
\usepackage[T1]{fontenc}
\usepackage[english]{babel}
\usepackage{amsmath}
\usepackage{newtxtext,newtxmath}
\usepackage{microtype}
\usepackage[a4paper,hmargin=16mm,top=13mm,bottom=16mm,footskip=8mm,columnsep=6mm]{geometry}
\usepackage{graphicx}
\usepackage[font=small,labelfont=bf,labelsep=period]{caption}
\usepackage[numbers,sort&compress]{natbib}
\usepackage[colorlinks=true,allcolors=blue]{hyperref}
\addto\captionsenglish{}
\AtBeginDocument{\setlength{\abovedisplayskip}{5pt plus 2pt minus 2pt}\setlength{\belowdisplayskip}{5pt plus 2pt minus 2pt}\setlength{\abovedisplayshortskip}{2pt plus 2pt}\setlength{\belowdisplayshortskip}{3pt plus 2pt minus 1pt}}

\newcommand{\bc}{\mathbf{c}}
\newcommand{\bW}{\beta^{\rm (geom)}_{\rm WGM}}
\hypersetup{pdftitle={Geometric-phase-induced breakdown of microresonators at fiber intersections},pdfauthor={M. Sumetsky}}
\title{\bfseries Geometric-phase-induced breakdown of\\ microresonators at fiber intersections}
\author{M. Sumetsky\\[4pt]
\normalsize\itshape Aston Institute of Photonic Technologies, Aston University, Birmingham B4 7ET, UK\\
\normalsize \href{mailto:m.sumetsky@aston.ac.uk}{m.sumetsky@aston.ac.uk}}
\date{}
\begin{document}
\twocolumn[
\begin{@twocolumnfalse}
\maketitle
\begin{abstract}
\noindent It has recently been shown that two optical fibers crossing in contact at a small angle $\alpha$ can form a high-$Q$ broadly tunable microresonator supporting whispering gallery modes (WGMs). Such microresonators are promising for signal processing, frequency comb generation, and sensing. However, the physical mechanism of their observed breakdown with increasing $\alpha$ has remained unknown, which hinders both the understanding of light propagation in tilted coupled fibers and the design of these microresonators. Here we show that the breakdown is caused by the geometric phase of the interfiber coupling, which grows linearly along the fibers at a rate proportional to $\alpha$. We find that, for conventional optical fibers and light frequencies $\sim200$~THz, the effect of the geometric phase becomes strong at $\alpha\sim20$~mrad, in agreement with the experimentally observed degradation of the resonators. As $\alpha$ increases within a few tens of milliradians, the spectral bandwidth of the microresonator shrinks, its modes leak into other modes and the continuum, and new high-$Q$ modes may appear.
\end{abstract}
\vspace{0.8em}
\end{@twocolumnfalse}
]
Optical microresonators, most commonly rings, spheres, toroids, and bottles, combine high quality factors with small mode volumes and have enabled remarkable advances in lasing, sensing and nonlinear optics~\cite{Vahala2003,Matsko2009,Strekalov2016,Sumetsky2019PQE,Yu2021}. Their spectra, however, are set at fabrication and hard to tune: heating, strain and electro-optic control shift the resonances only slightly~\cite{Dacha2025,vonKlitzing2001,Pollinger2009,Zhang2017}.

Recently, widely tunable microresonators were demonstrated at the intersection of two side-coupled optical fibers~\cite{LSA2023,Optica2025,OL2026,Nano2026}. Rotating one fiber by only 1--15~mrad tuned the free spectral range from 2 to 10~pm and reduced the axial length of the microresonator from a few millimeters to a few hundred microns~\cite{Optica2025}. Apart from their tunability, these resonators are in many ways similar to surface nanoscale axial photonics (SNAP) resonators~\cite{SumetskyOE2012}: in both, light is carried by whispering gallery modes (WGMs) that propagate slowly along the fiber near their cutoff frequency. Unlike SNAP resonators, however, they are formed entirely by the coupling between the WGMs of the two fibers, and this coupling determines their properties. So far the theory of microresonators induced by fiber side-coupling has relied on the adiabatic approximation, in which the WGMs are confined by effective cutoff-frequency potentials~\cite{LSA2023,Optica2025,OL2026,Nano2026}.

As shown in Ref.~\cite{Nano2026}, tilting the fibers adds a geometric phase to the WGM coupling, which grows along the fibers at a rate proportional to the tilt angle. A similar geometric phase, induced by twisting, was observed in the coupling between the cores of multicore fibers~\cite{Parto2019}. Very recently, it was shown that, in a closed loop of identical side-coupled fibers, the geometric phase alone can create arrays of microresonators, with no departure from adiabaticity~\cite{Sumetsky2026arXiv}. Here we demonstrate a different effect of the geometric phase: the nonadiabatic breakdown of microresonators induced at fiber intersections. As the tilt grows to a few tens of milliradians, the phase of the coupling changes along the fibers too fast compared with the coupling strength, and the resonator breaks down. The experimentally measured degradation of the spectra at $\sim$15~mrad~\cite{Optica2025} falls in the range where this breakdown begins.

\begin{figure}[!t]
\centering\includegraphics[width=\columnwidth]{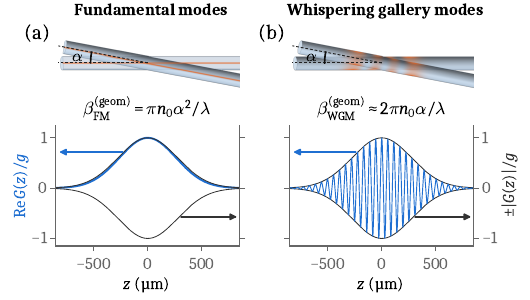}
\caption{Illustration of two fibers tilted by $\alpha$ and plots of their coupling for (a) fundamental modes (FM) guided in the cores of D-shaped fibers stacked with their flats in contact, and (b) WGMs circulating near the fiber surface. The plots show the real part of the coupling amplitude, ${\rm Re}\,G(z)=G_0(z)\cos(\beta^{\rm (geom)}z)$, normalized to its peak value $g$ (blue, left axis), with $\beta^{\rm (geom)}=\beta^{\rm (geom)}_{\rm FM}$ in (a) and $\beta^{\rm (geom)}=\beta^{\rm (geom)}_{\rm WGM}$ in (b), and its envelope $\pm|G(z)|/g=\pm G_0(z)/g$ (black, right axis). Here $G_0(z)$ is given by Eq.~(\ref{eq:G}) for straight fibers ($R_{\rm eff}=\infty$) and is used in both panels for comparison. Parameters: $\alpha=20$~mrad, $r_0=62.5~\mu$m, $n_0=1.44$, $\lambda=1.554~\mu$m, $m=352$, $\beta^{\rm (geom)}_{\rm FM}\approx1.16\times10^{-3}~\mu$m$^{-1}$, and $\beta^{\rm (geom)}_{\rm WGM}\approx0.113~\mu$m$^{-1}$.}
\label{fig:coupling}
\end{figure}

A comparison with a conventional directional coupler shows why the geometric phase is so important for WGMs. In couplers made of parallel side-polished or D-shaped fibers placed flat against each other~\cite{Bergh1980,Digonnet1982,Dyott1983}, and in small-angle X couplers of crossed planar waveguides~\cite{Adikan2006,Durr2005}, the coupled fundamental modes propagate along the waveguide axes. Let $\beta_{\rm FM}=2\pi n_0/\lambda$ be the propagation constant of the fundamental mode, where $\lambda$ is the vacuum wavelength and $n_0$ is the effective refractive index. Tilting one waveguide by a small angle $\alpha$ changes the projection of $\beta_{\rm FM}$ onto the other waveguide's axis to $\beta_{\rm FM}\cos\alpha$. The corresponding geometric phase of the coupling between nonparallel guides enters the coupled wave equations through the factor $\exp(i\beta^{\rm (geom)}_{\rm FM}z)$, where~\cite{Liang2007}
\begin{equation}
\beta^{\rm (geom)}_{\rm FM} = \beta_{\rm FM}(1-\cos\alpha) \approx \frac{\pi n_0\alpha^2}{\lambda}
\end{equation}
is second order in $\alpha$ (Fig.~\ref{fig:coupling}(a)).

In contrast, a slow WGM circulates around the fiber almost perpendicular to its axis, with azimuthal propagation constant $\approx2\pi n_0/\lambda$. Tilting the second fiber by $\alpha$ projects this propagation constant onto the second fiber's axis, so that $\smash{\bW}$ is first order in $\alpha$~\cite{Nano2026} (Fig.~\ref{fig:coupling}(b)):
\begin{equation}
\bW = \frac{m\alpha}{r_0} \approx \frac{2\pi n_0\alpha}{\lambda}.
\label{eq:bW}
\end{equation}
Here $m$ is the azimuthal number of the WGM and $r_0$ is the fiber radius. The ratio $\smash{\bW/\beta^{\rm (geom)}_{\rm FM}}$ is about $2/\alpha$, which is $\sim$200 at $\alpha\sim10$~mrad, within the range of $\alpha$ explored in Ref.~\cite{Optica2025}. As shown below, a tilt of a few tens of milliradians, negligible for a conventional coupler, destroys the adiabatic picture for slow WGMs.

Here we consider two fibers of radius $r_0$ in contact at $z=0$. Near $z=0$, the angle between their axes is $\alpha$, and the fibers have an effective curvature radius $R_{\rm eff}$ (the curvature is not shown in Fig.~\ref{fig:coupling}(b)). The separation between the fiber surfaces is~\cite{Nano2026}
\begin{equation}
\Delta d(z) = \frac12\left(\frac{1}{R_{\rm eff}} + \frac{\alpha^2}{2r_0}\right) z^2 ,
\label{eq:gap}
\end{equation}
so that for straight fibers $\Delta d(z) = \alpha^2 z^2/(4r_0)$~\cite{Optica2025}.

We denote by $\nu_{\bc}$ the cutoff frequency of the WGM with azimuthal and radial quantum numbers $\bc=(m,q)$. Let $\nu_{\bc1}$ and $\nu_{\bc2}$ be the cutoff frequencies, close to each other, of the WGMs $\bc1$ and $\bc2$ in fibers 1 and 2. Near these cutoffs, the axial dependences $\psi_j(z)$ of the WGMs in fibers $j=1,2$ satisfy the coupled wave equations (CWEs)~\cite{Nano2026}:
\begin{equation}
\begin{aligned}
&\eta\psi_1'' + (\nu-\nu_{\bc1})\,\psi_1 + G^*(z)\,\psi_2 = 0 ,\\
&\eta\psi_2'' + (\nu-\nu_{\bc2})\,\psi_2 + G(z)\,\psi_1 = 0 .
\end{aligned}
\label{eq:cwe}
\end{equation}
Here $\nu$ is the light frequency, $\nu_{\bc}=\nu_{\bc1}\le\nu_{\bc2}$, $\nu_{\bc2}-\nu_{\bc1}\ll\nu_{\bc}$, and $\eta=\nu_{\bc}/(2\beta_{\rm FM}^2)$ with $\beta_{\rm FM}=2\pi n_0/\lambda$. The coupling amplitude is determined by the gap $\Delta d(z)$ and the geometric phase as~\cite{Nano2026}
\begin{equation}
\begin{aligned}
&G(z)=G_0(z)\,e^{i\bW z},\\
&G_0(z)=g\exp[-\sigma\Delta d(z)], \qquad \sigma=\frac{2\pi(n_0^2-1)^{1/2}}{\lambda},
\end{aligned}
\label{eq:G}
\end{equation}
where $g$ is the peak value of $G_0(z)$ and $\bW z$ is the geometric phase, with $\bW$ determined by Eq.~(\ref{eq:bW}).

Commonly, $G_0(z)$ varies slowly. Then the CWEs, Eq.~(\ref{eq:cwe}), can be solved in the WKB approximation. Substituting $\psi_{1,2}=A_{1,2}(z)\exp[iS(z)\mp i\bW z/2]$ with slowly varying $S(z)$ and $A_{1,2}(z)$ removes the geometric phase from the coupling exactly. Then, in leading order, the local axial wavenumber $\beta(z)=S'(z)$ satisfies
\begin{equation}
\begin{aligned}
&\left[\nu-\nu_{\bc1}-\eta\left(\beta(z)-\tfrac{1}{2}\bW\right)^2\right]\\
&\times\left[\nu-\nu_{\bc2}-\eta\left(\beta(z)+\tfrac{1}{2}\bW\right)^2\right]=G_0^2(z),
\end{aligned}
\label{eq:disp}
\end{equation}
and the eigenfrequencies follow from the Bohr--Sommerfeld quantization rule $\oint \beta(z)\,dz=2\pi(n+\tfrac12)$, $n=0,1,2,\dots$.

For $\bW=0$, Eq.~(\ref{eq:disp}) gives $\beta^2(z)=[\nu-U^{(a)}_\pm(z)]/\eta$ with the adiabatic cutoffs
\begin{equation}
U^{(a)}_\pm(z) = \frac{\nu_{\bc1}+\nu_{\bc2}}{2} \pm \left[\frac{(\nu_{\bc1}-\nu_{\bc2})^2}{4}+G_0^2(z)\right]^{1/2} .
\label{eq:upm}
\end{equation}
This is the adiabatic approximation~\cite{Nano2026}, in which the WGMs are confined by $U^{(a)}_\pm(z)$.

For real $\beta(z)$, Eq.~(\ref{eq:disp}) has two solutions for $\nu$, which form its lower and upper branches. We define the WKB cutoffs $U_-(z)$ and $U_+(z)$ as the minima of these branches with respect to $\beta(z)$. For $\bW=0$, both minima are at $\beta(z)=0$, and the cutoffs reduce to $U^{(a)}_\pm(z)$. The turning points of the quantization rule are where $\nu=U_\pm(z)$.

For identical fibers ($\nu_{\bc1}=\nu_{\bc2}=\nu_{\bc}$), Eq.~(\ref{eq:disp}) is quadratic in $\beta^2(z)$, with roots
\begin{equation}
\begin{aligned}
\beta_\pm^2(z) = \frac{1}{\eta}\Bigl\{&\nu-\nu_{\bc}+\tfrac{1}{4}\eta(\bW)^2\\
&\pm\left[\eta(\bW)^2(\nu-\nu_{\bc})+G_0^2(z)\right]^{1/2}\Bigr\}.
\end{aligned}
\label{eq:branches}
\end{equation}
For $\bW=0$ they reduce to $\beta_\pm^2(z)=[\nu-U^{(a)}_\mp(z)]/\eta$. The localized modes belong to the lower branch $\beta_+(z)$, whose bottom is the cutoff
\begin{equation}
U_-(z)=\begin{cases}
\nu_{\bc}-G_0(z)+\tfrac{1}{4}\eta(\bW)^2,\\
\qquad\eta(\bW)^2\le 2G_0(z),\\[2pt]
\nu_{\bc}-G_0^2(z)/[\eta(\bW)^2],\\
\qquad\eta(\bW)^2\ge 2G_0(z),
\end{cases}
\label{eq:nutilde}
\end{equation}
while the upper cutoff is $U_+(z)=\nu_{\bc}+G_0(z)+\tfrac{1}{4}\eta(\bW)^2$. Near the contact, where $\eta(\bW)^2\le2G_0(z)$, $\beta_+(z)$ vanishes at $U_-(z)$, and the geometric phase lifts the adiabatic cutoff $U^{(a)}_-(z)$ by $\tfrac{1}{4}\eta(\bW)^2$. Far from the contact, where $\eta(\bW)^2>2G_0(z)$, $\beta_+(z)$ and $\beta_-(z)$ merge at $U_-(z)$, and $U_-(z)\to\nu_{\bc}$: the WGMs are uncoupled and keep their cutoff, reached where the axial wavenumbers in the fibers, $\beta(z)\mp\tfrac12\bW$, vanish. The geometric phase therefore lifts the bottom of the well but not its edges. The well becomes shallower by $\tfrac{1}{4}\eta(\bW)^2$ for $\eta(\bW)^2\le 2g$, while at larger tilts its depth decreases as $g^2/[\eta(\bW)^2]$.

\begin{figure}[tb]
\centering\includegraphics[width=\columnwidth]{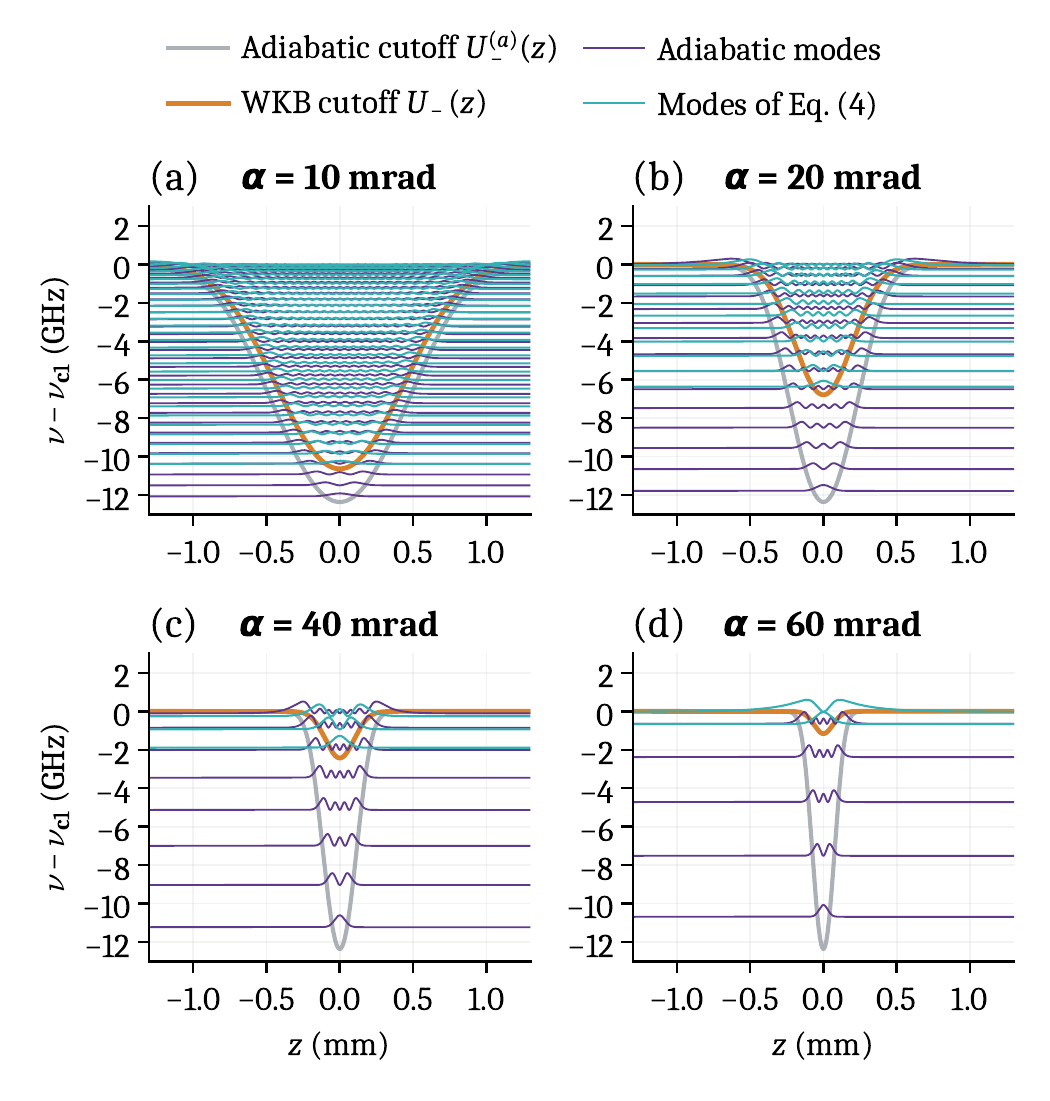}
\caption{Adiabatic cutoff $U^{(a)}_-(z)$, Eq.~(\ref{eq:upm}) (gray) and WKB cutoff $U_-(z)$, calculated from Eq.~(\ref{eq:disp}) (orange), for $g=20$~GHz, $\nu_{\bc2}-\nu_{\bc1}=20$~GHz, and $\alpha=10$, 20, 40 and 60~mrad. The other parameters are as in Fig.~\ref{fig:coupling}. Thin curves show the intensities of the localized modes, shifted vertically to their eigenfrequencies: $|\psi(z)|^2$ for the adiabatic equation $\eta\psi''+[\nu-U^{(a)}_-(z)]\psi=0$ (purple) and $|\psi_1(z)|^2+|\psi_2(z)|^2$ for the CWEs, Eq.~(\ref{eq:cwe}) (teal). All intensities in a panel are scaled to the same maximum.}
\label{fig:wells}
\end{figure}

Figure~\ref{fig:wells} illustrates this for straight fibers with $g=20$~GHz and $\nu_{\bc2}-\nu_{\bc1}=20$~GHz. As $\alpha$ increases from 10 to 60~mrad, the bottom of $U_-(z)$, found numerically from Eq.~(\ref{eq:disp}), rises from $\nu_{\bc1}-10.6$~GHz to $\nu_{\bc1}-1.2$~GHz. In contrast, $U^{(a)}_-(z)$, which depends only on $G_0(z)$, keeps its depth of 12.4~GHz and only narrows. The modes of the CWEs, Eq.~(\ref{eq:cwe}), follow $U_-(z)$: their number falls from 30 to 2, and their lowest eigenfrequency remains 0.26--0.54~GHz above the bottom of $U_-(z)$, whereas the number of adiabatic modes decreases only from 31 to 5. Remarkably, although the modes are calculated from Eq.~(\ref{eq:cwe}) without reference to $U_-(z)$, it closely envelops their intensity distributions: their outermost maxima lie inside the turning points of Eq.~(\ref{eq:disp}), beyond which they decay.

\begin{figure}[tb]
\centering\includegraphics[width=\columnwidth]{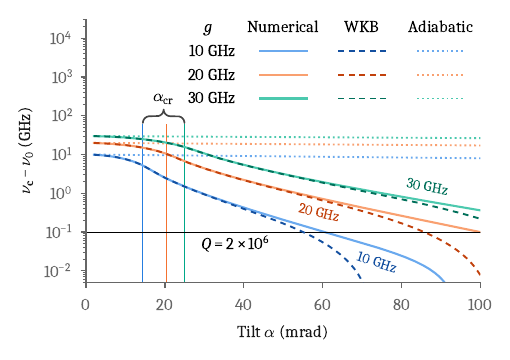}
\caption{Spectral bandwidth of the resonator, $\nu_{\bc}-\nu_0$, against tilt, for $g=10$, 20 and 30~GHz: numerical solution of the CWEs, Eq.~(\ref{eq:cwe}) (solid), WKB solution of Eq.~(\ref{eq:disp}) and Bohr--Sommerfeld rule (dashed), and adiabatic equation with the cutoff $U^{(a)}_-(z)$ (dotted). Vertical lines mark $\alpha_{\rm cr}$ of Eq.~(\ref{eq:alphac}), and the horizontal line marks the linewidth, about 0.1~GHz, of a resonator with $Q=2\times10^6$ experimentally observed in Ref.~\cite{Optica2025}. The other parameters are as in Fig.~\ref{fig:coupling}.}
\label{fig:two}
\end{figure}

To find the condition for the breakdown, we expand $U_\pm(z)$ to first order in $\eta(\bW)^2$ using Eq.~(\ref{eq:disp}), which gives
\begin{equation}
U_\pm(z)\approx U^{(a)}_\pm(z)+\frac{\tfrac14\eta(\bW)^2\,G_0^2(z)}{G_0^2(z)+(\nu_{\bc2}-\nu_{\bc1})^2/4},
\label{eq:Ulift}
\end{equation}
where the adiabatic cutoffs $U^{(a)}_\pm(z)$ are defined by Eq.~(\ref{eq:upm}). In the region of interest, where $G_0(z)\sim g$, using $\eta=\nu_{\bc}/(2\beta_{\rm FM}^2)=\nu_{\bc}\lambda^2/(8\pi^2n_0^2)$ and $m\approx2\pi n_0r_0/\lambda$, we find from Eq.~(\ref{eq:Ulift}) that the adiabatic condition holds provided that $\alpha\ll\alpha_{\rm cr}$, where
\begin{equation}
\alpha_{\rm cr}=2\left\{\frac{[g^2+(\nu_{\bc2}-\nu_{\bc1})^2/4]^{1/2}}{\nu_{\bc}}\right\}^{1/2}.
\label{eq:alphac}
\end{equation}
For $\nu_{\bc2}=\nu_{\bc1}$ this equation reduces to $\alpha_{\rm cr}=2(g/\nu_{\bc})^{1/2}$, which shows that, while the curvature of the fibers $R_{\rm eff}^{-1}$ changes the width of the resonator [see Eqs.~(\ref{eq:gap}) and (\ref{eq:G})], it does not affect $\alpha_{\rm cr}$. Equation~(\ref{eq:alphac}) also shows that a larger detuning $|\nu_{\bc2}-\nu_{\bc1}|$ or coupling $g$ moves the breakdown to a larger tilt angle $\alpha_{\rm cr}$.

To further investigate the nonadiabatic effect of the geometric phase, we consider interfiber coupling amplitudes $G_0(z)$ with maximum values $g=10$, 20 and 30~GHz, comparable to the experimentally observed and numerically calculated couplings~\cite{Optica2025,Nano2026}. For silica fibers with radius $r_0=62.5~\mu$m and $n_0=1.44$, we consider the fundamental radial WGM ($q=1$) with wavelength $\lambda=1.554~\mu$m, corresponding to the cutoff frequency $\nu_{\bc}\approx192.9$~THz, which for these parameters has azimuthal number $m=352$, i.e., $\bc=(352,1)$. From Eq.~(\ref{eq:alphac}), we find $\alpha_{\rm cr}=14$, 20 and 25~mrad for identical fibers, and 17, 22 and 26~mrad for a cutoff offset $\nu_{\bc2}-\nu_{\bc1}=20$~GHz, typical of nanometer differences in fiber radius~\cite{Nano2026}. These values of $\alpha_{\rm cr}$ lie close to the tilt where the experimentally measured spectra degraded~\cite{Optica2025}. Next, we solved the CWEs, Eq.~(\ref{eq:cwe}), numerically for straight, identical fibers with the parameters given above. We characterize the resonator by its spectral bandwidth estimated as $\nu_{\bc}-\nu_0$, where $\nu_0$ is the lowest eigenfrequency of Eq.~(\ref{eq:cwe}). Figure~\ref{fig:two} compares the numerical $\nu_{\bc}-\nu_0$ with that found from the adiabatic equation with the cutoff $U^{(a)}_-(z)$ and with the WKB solution of Eq.~(\ref{eq:disp}). It is seen from Fig.~\ref{fig:two} that, in contrast to the adiabatic bandwidth, which remains close to $g$, the numerical bandwidth falls to about $g/2$ at $\alpha=\alpha_{\rm cr}$ and to about $g/10$ at $\alpha=2\alpha_{\rm cr}$ for all three values of $g$. The WKB solution agrees well with the numerical one for $\alpha<40$~mrad.

\begin{figure}[tb]
\centering\includegraphics[width=\columnwidth]{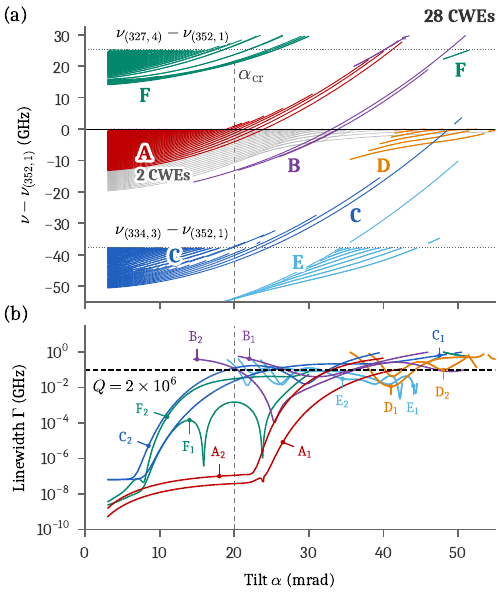}
\caption{Localized modes of 28 CWEs (14 WGMs in each fiber) with linewidths $\Gamma<1$~GHz; $g=20$~GHz, $R_{\rm eff}=\infty$, identical fibers. (a) Eigenfrequencies $\nu$ relative to the cutoff frequency $\nu_{(352,1)}$. Colors and letters denote the groups of modes described in the text. Gray lines: two CWEs, Eq.~(\ref{eq:cwe}). Dotted lines: cutoffs $\nu_{(334,3)}$ and $\nu_{(327,4)}$. (b) Linewidths of the two lowest modes of each group (for B, the two narrowest), with subscripts counting from the lowest eigenfrequency; gaps mark unconverged $\Gamma$ near the cutoffs. Dashed lines: $\alpha_{\rm cr}$ of Eq.~(\ref{eq:alphac}) and $Q=2\times10^6$.}
\label{fig:leak}
\end{figure}

The interfiber coupling also mixes the WGM $\bc=(352,1)$ with WGMs with other azimuthal and radial numbers $\bc'=(m',q')$, whose cutoffs are $\nu_{\bc'}=\nu_{\bc}-\delta_{\bc'}$. For ideal identical fibers, with $r_0=62.5~\mu$m and $n_0=1.44$, we include, for each $q'$ from 2 to 14, the WGM with the same polarization whose cutoff is closest to $\nu_{\bc}$: $\bc'=(342,2)$, $(334,3)$, $(327,4)$, $(320,5)$, $(314,6)$, $(309,7)$, $(303,8)$, $(298,9)$, $(293,10)$, $(288,11)$, $(284,12)$, $(279,13)$, and $(275,14)$, with $\delta_{\bc'}=72$, 38, $-25$, 254, 232, $-155$, 175, 76, 91, 205, $-166$, 115, and $-108$~GHz. These cutoffs were calculated numerically, while the interfiber coupling of WGMs $\bc'$ and $\bc''$, including (352,1), was estimated, similar to Ref.~\cite{Nano2026}, as $g(-1)^{q'+q''}\exp[-(m'-m'')^2/(4\sigma r_0)]$ with the phase gradient $(m'+m'')\alpha/(2r_0)$. WGMs with larger $q'$ are not included, since their direct coupling to the WGM (352,1) is below $0.004g$. Taking into account all these couplings, we extended Eq.~(\ref{eq:cwe}) to 28 CWEs for the 14 WGMs in each fiber and solved them numerically with absorbing boundaries for $g=20$~GHz. Figure~\ref{fig:leak} compares the eigenfrequencies of localized modes of the 28 CWEs with linewidths below 1~GHz with those of the two CWEs of Eq.~(\ref{eq:cwe}). At small $\alpha$, the groups A, C, and F lie below the cutoffs $\nu_{(352,1)}$, $\nu_{(334,3)}$, and $\nu_{(327,4)}$, respectively. The additional cutoffs lift the A modes by $\approx6.5$~GHz compared with those of the two CWEs. With increasing $\alpha$, the spectral bandwidths of these groups shrink, and their modes become leaky and cross the corresponding cutoffs. The lowest A mode crosses $\nu_{(352,1)}$ at $\alpha\approx24$~mrad~$\sim\alpha_{\rm cr}$. The modes B are mostly composed of WGM (334,3). At larger $\alpha$, new modes appear below $\nu_{(352,1)}$ (D) and below $\nu_{(334,3)}$ (E). The modes D, like A, are mostly composed of WGM (352,1), and their $Q$ exceeds $2\times10^6$ at $\alpha\approx38$--44~mrad. The gap in the spectrum of group F disappears if the geometric phase or the coupling between the WGMs (327,4) and (352,1) is removed. We suggest that, at $\alpha\lesssim\alpha_{\rm cr}$, this gap can be explained by an avoided crossing: the lower cutoff $U_-(z)$ of the WGM (327,4) and the upper cutoff $U_+(z)$ of the WGM (352,1), determined by Eq.~(\ref{eq:disp}) for each WGM separately, cross on both sides of the contact, and the coupling between these WGMs in the presence of the geometric phase opens the gap. The eigenmodes calculated with two CWEs approximate the A modes at small tilts and the D modes at large tilts, but have no counterpart at intermediate tilts, where the closeness of the B modes to their levels is accidental. We found that increasing the number of CWEs from 16 ($q'\leq8$) to 28 shifts the eigenfrequencies of the groups A, C, D, E, and F by less than 1~GHz and those of B by less than 1.5~GHz, but can change the linewidths by orders of magnitude. However, adding further WGMs with $q'$ from 15 to 19 changes the linewidth of the mode $\mathrm{D}_1$ by about 10\% or less and that of $\mathrm{C}_1$, for $\alpha>16$~mrad, by less than 30\%. Linewidths below $\sim10^{-3}$~GHz ($Q\sim2\times10^8$) are only estimates, since they are sensitive to the WGMs not included.

In summary, we have shown that the breakdown of microresonators induced at the intersection of two optical fibers is caused by the geometric phase of the interfiber coupling. The adiabatic theory, which ignores this phase, is valid only for tilts well below the characteristic angle $\alpha_{\rm cr}\sim2(g/\nu_{\bc})^{1/2}$. For the characteristic interfiber coupling $g\sim20$~GHz and cutoff frequency $\nu_{\bc}\sim200$~THz, we find $\alpha_{\rm cr}\sim20$~mrad, in agreement with experimental observations~\cite{Optica2025}. The WKB solution of the two CWEs, which includes the geometric phase, describes the shrinking of the spectral bandwidth remarkably accurately for $\alpha<40$~mrad. Coupling to WGMs with other azimuthal and radial numbers reduces the bandwidth further. As $\alpha$ increases within a few tens of milliradians, the microresonator spectrum shrinks and its modes become leaky, while new high-$Q$ modes may appear.

\medskip\noindent\textbf{Funding.} Engineering and Physical Sciences Research Council (EP/X03772X/1, EP/W002868/1).

\medskip\noindent\textbf{Disclosures.} The author declares no conflicts of interest.

\medskip\noindent\textbf{Data availability.} Data underlying the results presented in this paper are not publicly available at this time but may be obtained from the author upon reasonable request.

\end{document}